\pdfoutput=1
\documentclass[11pt,a4paper]{article}
\usepackage[utf8]{inputenc}
\usepackage[T1]{fontenc}
\usepackage{lmodern}
\usepackage{microtype}
\usepackage[margin=2.5cm]{geometry}
\usepackage{amsmath,amssymb}
\usepackage{graphicx}
\usepackage[numbers,sort&compress]{natbib}
\usepackage[colorlinks=true,linkcolor=blue,citecolor=blue,urlcolor=blue]{hyperref}
\providecommand{\doi}[1]{\href{https://doi.org/#1}{doi:#1}}

\newcommand{\CRdoi}{10.5802/crphys.298}

\title{From disorder endured to disorder harnessed: the transmission matrix for imaging, quantum optics and computing in complex media}
\author{Sylvain Gigan\\[4pt]
\small Laboratoire Kastler Brossel, Sorbonne Université, École Normale Supérieure--Université PSL,\\
\small CNRS, Collège de France, 24 rue Lhomond, 75005 Paris, France\\
\small \href{mailto:sylvain.gigan@lkb.ens.fr}{sylvain.gigan@lkb.ens.fr} \quad ORCID: \href{https://orcid.org/0000-0002-9914-6231}{0000-0002-9914-6231}}
\date{}

\begin{document}
\maketitle

\begin{center}
\fbox{\begin{minipage}{0.9\linewidth}\small
\textbf{Note.} This is an English translation, prepared by the author, of the article
\emph{``Du désordre subi au désordre appris : la matrice de transmission pour l'imagerie,
l'optique quantique et le calcul en milieux complexes''}, published in French in
\emph{Comptes Rendus. Physique} \textbf{27} (2026), 569--583, \url{https://doi.org/\CRdoi}. The French article is the
version of record. In case of discrepancy, the French version prevails.
\smallskip

\emph{Editor's note (C. R. Physique):} Sylvain Gigan is the 2025 winner of the prize Cécile DeWitt-Morette/École de physique des Houches/CFM Fondation pour la recherche.
\end{minipage}}
\end{center}

\begin{abstract}
The propagation of waves in complex media, and of optical waves in particular, is a very active field of research. In this article, we revisit the measurement of the transmission matrix of light through a scattering medium, introduced in 2010, which laid the foundation for our group's work. Starting from its roots in mesoscopic physics, we show how a single object, the transmission matrix, can be read in three complementary ways, and we review the applications it has found across a range of fields, from biological imaging to quantum optics, and from optical computing to biophysics. We conclude with some reflections on the limitations of the approach and the challenges ahead.
\end{abstract}


\section{Introduction: from disorder endured to disorder harnessed}

Wave propagation, whether acoustic or electromagnetic, is described by a body of theoretical and experimental knowledge built over nearly two centuries, from Huygens to Maxwell, by way of d'Alembert, Fresnel and Arago (whose legacy the \emph{Comptes Rendus} carry), to name only a few of the pioneers. While the extension of wave physics to quantum physics was probably the great advance of twentieth-century physics, classical waves and their propagation also acquired major technological importance: from radio waves for communication, with Marconi, to the laser revolution in the second half of the twentieth century and the emergence of photonics as a key technology of the digital revolution. Most of the world's data traffic travels through optical fibers, and the processors of large computing centers communicate through optical links. In parallel, for imaging, optical waves (in microscopy), ultrasound and radio waves have opened fascinating new fields, for example in biology, medicine and astronomy. In the twenty-first century, the AI revolution, the development of quantum computers, 6G and space communications also rely, less visibly, on the control of waves, in particular optical waves and microwaves: optical interconnects in data centers, lasers for cooling and controlling qubits, antennas and beamforming for communications.

Knowing the equations of propagation, Maxwell's equations in this case, does not mean being able to solve them in every situation. Even within the confines of linear wave propagation, which one might think very simple and well understood, a frontier remains: wave propagation in ``complex'' media, where by complex we mean a medium whose structure strongly perturbs wave propagation, by scattering the waves or by subjecting them to multiple reflections and intricate paths, as in a reverberating cavity. The key parameter is the mean free path, defined as the average distance traveled by a wave before being scattered. In the extreme regime of fully disordered, thick media, that is, media much larger than the mean free path, waves undergo a very large number of interactions with the structure: this is the multiple scattering regime. For optical waves, on which we will focus, this regime corresponds to whatever is white and opaque, and such media are the rule rather than the exception: snow, fog, paper, a glass of milk, but also most biological media, from eggshell to chicken breast, are multiply scattering media. Of course, the medium can also be absorbing, which changes its color. Wavelength-independent absorption yields grey, all the darker as absorption dominates over scattering, down to black. Wavelength-dependent absorption yields the complementary color: blood, for instance, which absorbs in the blue, gives tissues their red or pink color. Whether for imaging or for communications, scattering is obviously a strong limitation: it is hard to see through fog, or to image deep inside biological tissue with a microscope.

Alongside these practical considerations, wave propagation in complex media has been, since the 1960s, a topic of major fundamental interest, initially motivated by the understanding of electronic transport. This is the field of mesoscopic physics. A central topic has been the understanding of conductance fluctuations, related to disorder, and the emergence of non-trivial correlations that survive disorder (such as the ``memory effect'' discussed below), as well as the demonstration of a universal disorder-induced phenomenon, Anderson localization \cite{anderson1958}, in which disorder modifies transport and can turn a conductor into an insulator. This phenomenon remains an active research topic today, in particular for light. The fundamental theoretical tool of most of this work has been the scattering matrix $S$ \cite{beenakker1997}: since the system, however disordered, remains linear, the relation between its input and output modes can be described by this matrix. By mode, we mean a component of a basis onto which the incoming (or outgoing) wave is decomposed at the surface of the medium. For a waveguide or a fiber, these are the propagation eigenmodes, finite in number; for an open scattering medium, one counts diffraction-limited spots, whose number $N$ is of the order of $A/\lambda^2$ per polarization for an area $A$ illuminated at wavelength $\lambda$, that is, several million for one square millimeter in visible light. The matrix $S$ relates the complex amplitudes on the $2N$ incoming modes (on both sides of the medium) to those on the $2N$ outgoing modes. Of course, since the disorder is only known statistically, only the study of the statistics of these matrices could describe these various phenomena (conductance fluctuations, correlations, localization).

In ultrasound, as in electromagnetism and optics, several ingredients make it possible to go beyond these statistical aspects and beyond global transmission. First, the availability of coherent sources, monochromatic or pulsed. These sources can be multichannel, for instance arrays of acoustic transducers or of radiating antennas (for radar), or, in optics, rely on the combination of coherent laser sources with spatial light modulators (SLMs). Liquid-crystal modulators, for example, can modulate the phase or the amplitude of a large number of modes. Beyond wave control, one must emphasize the ability to measure the resulting wave, also over a large number of modes, with a spatial resolution close to, or even below, the wavelength. This made it possible, in the 1990s in acoustics (driven in particular by Mathias Fink's group \cite{fink1997}), then in the 2000s in optics, to begin finely controlling and detecting waves in complex media, and to ``play'' finely with disorder. It thus became possible to focus at the diffraction limit inside and through strongly scattering media, using the concepts of time reversal, phase conjugation or wavefront optimization. A turning point in optics was the seminal experiment of Vellekoop and Mosk \cite{vellekoop2007}: by shaping the incident wavefront pixel by pixel with an SLM, they focused light through a layer of white paint, that is, concentrated it into a single spot behind an opaque medium, despite multiple scattering. Taken together, these major results launched a new field: wave control in complex media \cite{mosk2012}.

\begin{figure}[tbp]
  \centering
  \includegraphics[width=\linewidth]{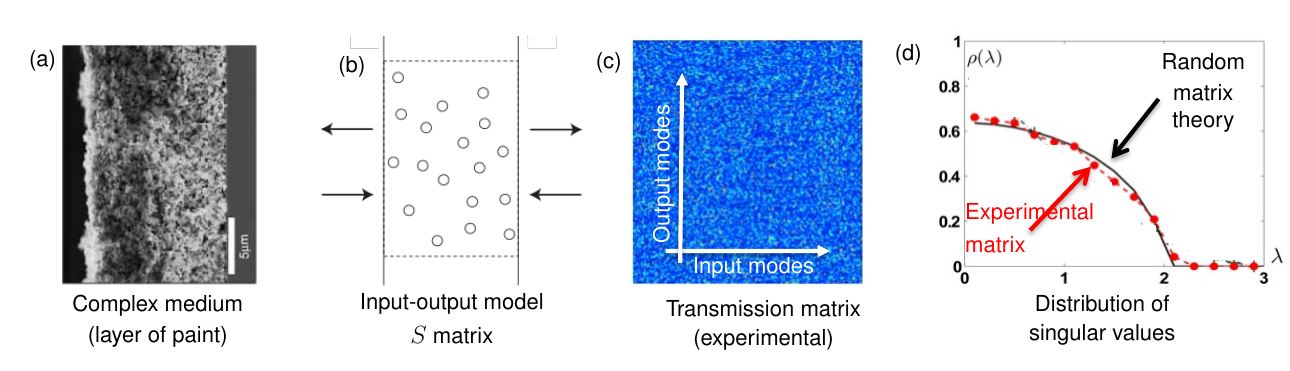}
  \caption{Concept of the measurement of the transmission matrix of a scattering medium (adapted from \cite{gigan2022}): (a) cross-section of the medium (layer of paint); (b) input-output model and scattering matrix $S$; (c) measured transmission matrix; (d) distribution of singular values, compared with random matrix theory.}
  \label{fig:tm}
\end{figure}

This is the context of our own contribution. The contribution of my group, published in 2010, was to show that it was possible, in optics, to measure the transmission matrix of a complex medium, that is, the block of the scattering matrix $S$ that connects the incoming modes on one side of the medium to the outgoing modes on the other side. To do so, we used a spatial modulator on one side, sending a complete basis of modes onto the pixels of the SLM, and measured the output field on a camera with a method derived from digital holography~\cite{popoff2010} (Figure~\ref{fig:tm}). Several remarks are in order. First, one only measures a partial transmission matrix, between a certain number of modes defined by the pixels of the SLM and of the camera: one in fact only has a subpart of the full transmission matrix. This has a strong impact on the mesoscopic effects that can be measured in it, and in practice makes the measured matrix very close to a ``perfect'' random matrix, that is, one without correlations: a matrix whose elements are independent complex Gaussian random variables, and whose singular value distribution follows the Marchenko--Pastur law (Figure~\ref{fig:tm}d). The full transmission matrix, by contrast, would bear the imprint of mesoscopic correlations, in particular a ``bimodal'' distribution of transmission eigenvalues, that is, channels that are either almost fully open or almost fully closed \cite{beenakker1997}; by measuring only a small subpart of it, one erases nearly all traces of these correlations \cite{goetschy2013}. This point will be important for what follows, and will successively be a limitation and then a resource.

The fascinating but also very difficult quest to reveal mesoscopic effects in the transmission matrix was pursued in particular by Allard Mosk's group \cite{akbulut2016}; this was not our choice, and we focused on the applications of this partial matrix.

A second remark is that the measurement of the transmission matrix of a complex medium has been pushed further, by my group and by others, to make it simpler and more robust: use of faster or intensity-only modulators \cite{akbulut2011}, algorithms to infer the transmission matrix from intensity images \cite{dremeau2015}, measurements over large numbers of modes, extension of spatial control to spatiotemporal control and to ultrashort pulses, with the development of the multispectral transmission matrix \cite{andreoli2015,mounaix2016a} and of its time-resolved analogue \cite{mounaix2016b}. A final remark is that the formalism has been extended to reflection \cite{kang2015,lambert2020}, as well as to other systems such as multimode fibers, which have become a research field in their own right owing to their importance for communications and for endoscopic imaging \cite{cao2023}. For this part, I refer the reader to the review article written with Stefan Rotter, my long-standing collaborator on all these fundamental aspects, which connects the historical work in mesoscopic physics with the new field opened by the transmission matrix \cite{rotter2017}. This entry point has shaped the work of our group ever since.

A single object, the transmission matrix, can thus be read in three ways: as an imaging system, as a quantum channel and as a computer. It is this threefold reading, and its perspectives, that we now discuss.

\section{Three lines of work}

Since 2010, our group has pursued three ways of exploiting the transmission matrix that seemed important to us: imaging, quantum optics and, somewhat later, optical computing. We now summarize these main contributions, before devoting more space to the perspectives of this work.

\subsection{Imaging}

In imaging, our first work on the transmission matrix showed that, once the matrix of a medium is known, one can focus light onto a diffraction-limited spot at a chosen position. This is a necessary but not sufficient step for imaging: retrieving an image non-invasively and in depth has required a considerable effort from the community \cite{horstmeyer2015}, combining several approaches: faster modulators, of course (living tissues move, so the matrix changes over time), but above all various so-called ``guide star'' methods, by analogy with astronomy, where bright light sources are created in the upper atmosphere with lasers in order to measure the wavefront for adaptive optics. The underlying problem is the following: measuring the transmission matrix requires access to the field on both sides of the medium; yet, to see inside living tissue, one only has access to one side, and one cannot place a detector inside. A guide star is precisely a way around this obstacle, by creating a real or virtual source in depth. Over these years, the work of the group has been to explore the many facets of the concepts of transmission matrix and wavefront control, and to try to go beyond them by circumventing their limitations or by exploiting their blind spots.

Three families of answers emerge from our work. The first aims at accessing the light intensity in depth non-invasively: this is the exploration of photoacoustics, where the absorption of light in depth by an absorbing target generates an acoustic wave which, unlike light, is not scattered by tissue and can therefore be localized. In a series of works carried out in collaboration with the group of Emmanuel Bossy (then at Institut Langevin, now at Université Grenoble Alpes), we thus showed the ability of photoacoustics to guide light in depth \cite{chaigne2014np,bossy2016}, in particular by measuring a ``hybrid'' photoacoustic transmission matrix \cite{chaigne2014np}. The second exploits a correlation that can be used even when the matrix is unknown, the memory effect \cite{feng1988,freund1988}, which makes it possible either to scan a previously obtained focus over a small area or, in detection, to infer the distance between neighboring sources from the correlations of the detected pattern. It is this latter effect that we first used for the ``passive'' imaging of a fluorescent object \cite{bertolotti2012,katz2014}, without any need to know the matrix or to control the incident wavefront.

The third gives up the coherence requirement to focus on intensity measurements and on the imaging of incoherent objects: in a series of works, we combined wavefront control and the memory effect for deep imaging based on fluorescence \cite{boniface2019,blochet2017,darco2022}. We thus turned to our advantage the incoherent nature of fluorescence emission, that is, the fact that the intensity image of a fluorescent object, even when scrambled by scattering, remains the sum of the intensities of the light emitted by each point source of the object, and can be recovered \cite{baek2023,baek2025,zhao2024}. An aspect that has become increasingly important in our work is the algorithmic part, which involves a co-design of the reconstruction algorithms and of the imaging system (which can sometimes be greatly simplified). This is the now very active field called ``computational imaging'', which, with Hilton Barbosa de Aguiar, we have worked to couple with the field of complex media and with wavefront control tools.

These three strategies are only valuable if they survive the transition from the optical bench to real tissue. We have been keen not only to develop new methods useful for deep imaging, starting from proof-of-concept experiments emulating light scattering by tissue with simple samples, ranging from a layer of paint to a layer of adhesive tape, ground glass or a layer of Parafilm, but also to collaborate with biologists (through a long-standing collaboration with the group of Laurent Bourdieu at the ENS Biology Department), in particular to transfer these concepts to biological systems that are simple but nonetheless interesting, from mouse skull bone and tissue slices (usually brain), fixed or fresh \cite{blochet2017}, to in vivo imaging in the brain \cite{blochet2023}. More recently, we have turned to functional brain imaging, that is, the detection of neuronal activity through the fluorescence generated in genetically modified mice. We started from proof-of-concept experiments \cite{moretti2020,soldevila2023}, then pushed this towards in vivo imaging thanks to our collaborators \cite{sarafraz2024}. It is in this transition to living tissue that the limitations discussed below become apparent: fast tissue decorrelation, reduced field of view, photon budget. These methods still lack the speed and the field of view that would make them a routine tool in neuroscience.

\begin{figure}[tbp]
  \centering
  \includegraphics[width=0.8\linewidth]{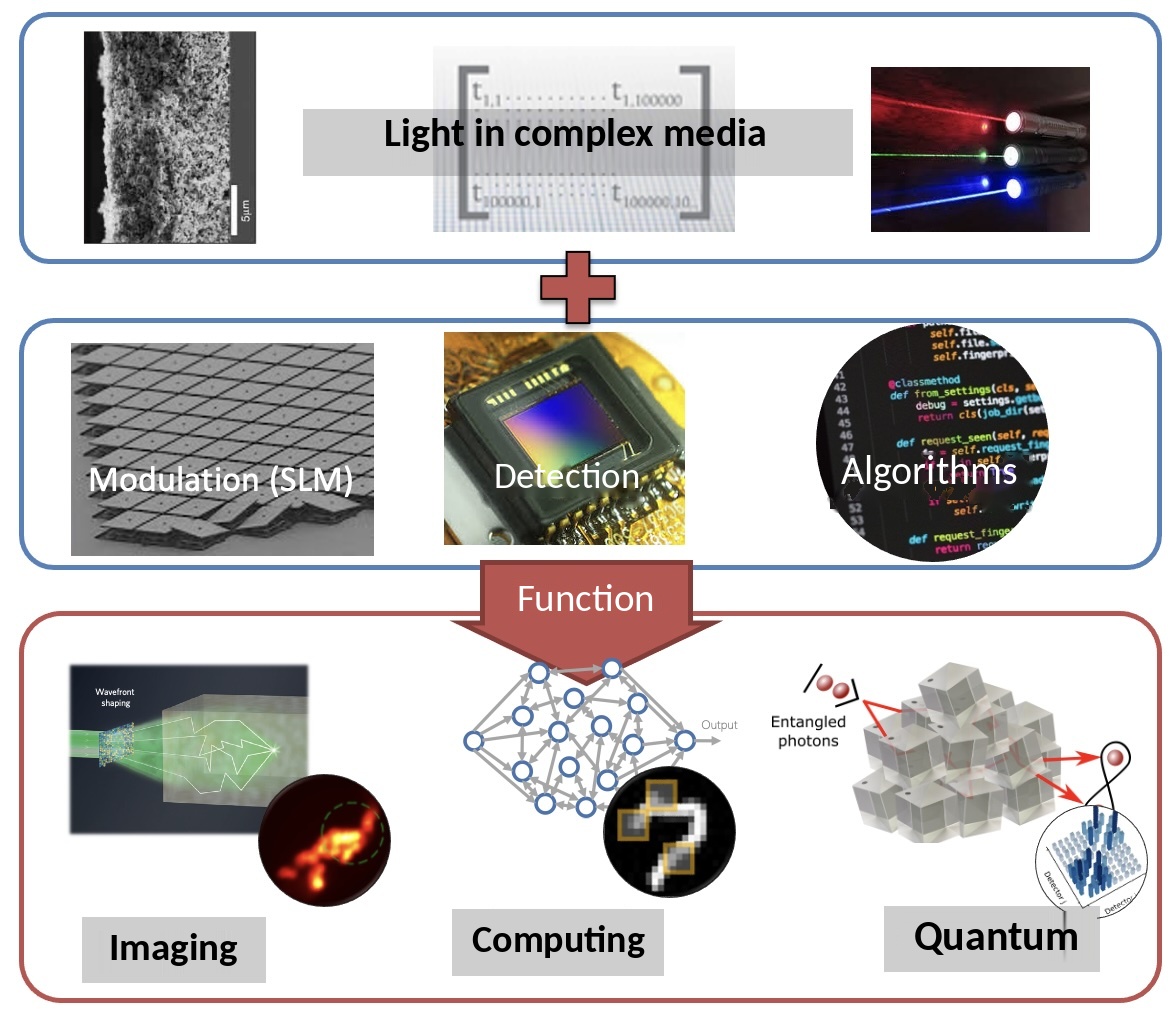}
  \caption{From concept to applications. Starting from light in complex media and from the means of modulation, detection and computation, the medium becomes in turn an imaging system, a computer and a quantum optical circuit.}
  \label{fig:synthese}
\end{figure}

\subsection{Quantum optics}

Whereas imaging seeks to know the matrix in order to invert it, quantum optics asks the same object a different question: what becomes of a non-classical state when it undergoes this transformation? In quantum optics, the work of the group began as early as 2012, with the start of Hugo Defienne's PhD, around the following question: given the linearity of a complex medium and its lossless character (in theory), can disorder be exploited as a platform to generate interesting non-classical states? When we became interested in it, the field had been little explored, with mostly theoretical publications \cite{beenakker2009} and a very few works measuring quantum correlations in speckle \cite{pires2012}. After a first work \cite{defienne2014} highlighting the difficulty of working with a thick 3D disordered medium, owing to the very large number of modes to be controlled, which makes efficient control difficult, we focused on multimode fibers. We sought to show how, by using wavefront control to control and enhance the correlations between spatial modes, disorder could be made ``useful'': we thus showed, in a first work, that one could implement a fully arbitrary beam splitter and reproduce the canonical Hong--Ou--Mandel photon bunching effect, but also generalize it to an antibunching-like effect, in which the intensity coincidences between two output positions were doubled rather than suppressed \cite{defienne2016}, introducing along the way the concept of the $N$-photon transmission matrix. This $N$-photon transmission matrix, which relates the amplitudes of the $N$-photon input states to those of the output states, can be derived from the classical transmission matrix (through its permanents), and wavefront control makes it possible to select within it the desired circuit, without having to fabricate it. It is in this sense that disorder becomes a platform: a reconfigurable quantum optical circuit whose connectivity is provided for free by physics. This principle has been generalized over the years to larger circuits, with 4 modes \cite{leedumrongwatthanakun2020} and then 22 \cite{makowski2024}. More recently, still in close collaboration with the group of Hugo Defienne, now specialized in this topic, we have explored other non-classical applications \cite{courme2023prx}, in particular the possibility of using a complex medium to violate Bell inequalities by exploiting the random nature of polarization in speckle \cite{courme2025}, or for non-classical optimization \cite{courme2026opt}.

\subsection{Optical computing}

The third and last major line of work has concerned the use of complex media to compute. It is also where the relationship to the matrix is reversed: the point is no longer to know it, but merely to know that it is random. The original idea came from imaging, and from initially chance discussions with colleagues from signal processing (Laurent Daudet, Igor Carron), to exploit this randomness. We first carried out a work on compressive imaging \cite{liutkus2014}: the medium becomes a measurement device performing an ``ideal'' random mixing of an incident image, which can then be reconstructed algorithmically under sparsity constraints (that is, by assuming, and enforcing through a regularization term, that the image can be described by few nonzero coefficients in a suitable basis), with a number of measurements far below the conventional Shannon limit. The conceptual leap towards optical computing came in 2016 \cite{saade2016}, when we conceptualized the possibility of using a disordered medium to perform an optical ``random projection'', opening a bridge to the whole body of work in information theory (such as the Johnson--Lindenstrauss lemma, which shows that a random projection preserves norms and inner products) and in machine learning built around this concept.

Beyond the entrepreneurial adventure of LightOn, this work has led (within a long-standing collaboration with Florent Krzakala) to a number of pioneering results on reservoir computing \cite{rafayelyan2020,dong2018,wang2025lsa}, Ising simulators \cite{pierangeli2021,jacucci2022,delloye2025} and new training methods \cite{launay2020,wang2026pnas}. A point that is not a detail is that there is an important conceptual leap between compressive imaging and computing applications: to compute, one no longer needs to know the matrix exactly, only to know that it is random, which makes it possible to exploit a matrix whose dimensions would make its measurement completely unrealistic. Another important aspect is the ``physical'' guarantee of randomness, provided by multiple scattering. While mesoscopic physics teaches us that residual correlations also exist in the matrix, studies have shown that these effects tend to vanish when the full matrix is not measured \cite{goetschy2013}, turning a limitation (the difficulty of measuring the full matrix) into an algorithmic advantage.

More recently, we have examined the limits of these linear and fixed random projections, and have tried to explore systematically how to go beyond this paradigm: inserting nonlinear materials \cite{wang2024ncs} or using passive reverberation \cite{xia2024} to increase the expressivity of these projections, adding trainable parameters \cite{wang2026tron}, coupling and training with other computing architectures \cite{wang2026pib}. We have thus shown that this approach, original compared with conventional optical computing \cite{wetzstein2020}, could be competitive in terms of performance and data size, while remaining very simple to implement, and could bring a potential advantage on modern AI tasks, such as the training of language models with several hundred million parameters.

\subsection{Other directions}

Beyond these three main directions, all of which, it should be noted, have been strongly tied to external collaborations, the group has explored other questions related to propagation in complex media. Two deserve mention. First, the use of disorder to generate optical forces or disordered potentials \cite{volpe2014,volpe2014speckle,frangipane2019,jacucci2024}, with strong connections to biophysics, for example to study the motion of Brownian particles or of microorganisms in disordered light potentials. Second, one cannot fail to mention a deeply fundamental question concerning the existence \cite{pierrat2014} and the experimental demonstration \cite{savo2017} of an extremely counter-intuitive invariance property of waves in complex media: the fact that the mean path length (or, more precisely, the dwell time) of a wave in a complex medium is independent of the structure of the medium and depends only on its volume; a property that we have extended to other systems \cite{davy2021,frangipane2019}; see also this popular-science article on the topic \cite{gigan2026}. This last detour, seemingly far from the three main lines, shares with them the same conclusion: disorder treated as an exploitable property rather than as a nuisance.

\section{Perspectives}

After this overview, it is legitimate to ask what links these different paths, and what the perspectives of this work are. We examine them in turn, before returning in the conclusion to what connects them.

\subsection{Imaging}

In imaging, after nearly two decades of work since the turning point initiated by Vellekoop and Mosk, marked by spectacular conceptual advances that continue to this day, the community, despite all hopes, faces a technological wall that seems almost insurmountable on the way to a broad application to biology. First, the decorrelation of biological media, manageable in fixed or ex vivo samples, can be very fast (of the order of a millisecond) in living tissue; yet focusing or imaging inside a medium typically requires tens, or even hundreds, of iterations with a modulator. Liquid-crystal phase modulators reach at best a few hundred hertz, and MEMS modulators a few kilohertz. A few notable exceptions exist \cite{feldkhun2019,blochet2023,lassiette2026}, but they remain limited to a few tens of modes and are far from widespread. An additional challenge lies in the electronics and algorithms, which in practice impose substantial computing needs and very low latencies, requiring an engineering effort beyond the reach of an academic laboratory.

Another problem is the field of view, typically limited by the memory effect, that is, by the extent of the region over which a given wavefront correction, computed for one point, remains valid (the isoplanatic patch, in the vocabulary of adaptive optics). This region, in principle very large for a thin medium, shrinks rapidly with depth until it vanishes completely \cite{schott2015,judkewitz2015}. There are hopes of gaining a little \cite{kadobianskyi2018,blochet2019,yilmaz2019,yilmaz2021}, but they remain limited and impractical to implement. Many more computational approaches can in principle yield wide-field images despite a reduced isoplanatic patch, by stitching together different regions, but they remain limited for now to proofs of principle \cite{weinberg2024,boniface2020,zhu2022}. A final problem is the signal: going deeper, with much less time available to find a focus because of the decorrelation of the medium, the photon budget quickly becomes very difficult to maintain, whatever the method considered \cite{mosk2015}.

At present, a few approaches nevertheless remain relevant and are applied in vivo, such as imaging through the mouse skull, bone being very stable and very thin \cite{park2015,blochet2023,moretti2020}, and approaches based on the time-resolved reflection matrix \cite{badon2016,kang2015}, which are very effective but limited to shallow depths, since they rely on ballistic or quasi-ballistic photons. An extremely ambitious and promising approach aims to reconstruct the scattering medium in volume, gradually and computationally. While it does not directly solve the problem of temporal stability, it potentially provides an elegant answer to wide-field imaging, with a few pioneering, still exploratory works in this area \cite{kamilov2015,thendiyammal2020,darco2022,baek2025}. Finally, more and more approaches use AI to try to improve image reconstruction, significantly improving the results, without however circumventing the ``hard'' limits stated above.

One field nevertheless stands out: multimode fiber endoscopy circumvents the problem, since a multimode fiber, even when inserted into tissue, is much more stable, or subject to more tractable perturbations \cite{turtaev2018,vazrimoli2024}. Note also that, as often in science, original solutions sometimes come from unexpected directions: it was recently shown that biological tissue can be made transparent in vivo by modifying the macroscopic refractive index of the medium \cite{ou2024}. The idea is disarmingly simple: a food dye that absorbs strongly in the blue raises, through the Kramers--Kronig relations, the refractive index of water in the red up to that of lipids and proteins, and the tissue stops scattering. Another route is to find transparent model organisms, such as \emph{Danionella} \cite{schulze2018}, a fish that remains transparent even in adulthood and has the potential to replace the zebrafish in biology. Although these methods are still emerging, they show that deep imaging of biological media remains an active frontier.

Finally, note that recent developments in optics have not taken place in isolation, but in constant dialogue with imaging techniques using other types of waves, acoustic \cite{aubry2022} or electromagnetic \cite{saigretardif2022}, the different approaches feeding into and influencing one another. Our group has also explored other types of waves, in particular in the THz domain \cite{mukherjee2026}.

\subsection{Quantum optics}

Whereas imaging runs into a well-identified technological wall, quantum optics in complex media has so far faced a problem of adoption rather than of technology. In quantum optics, the study and use of complex media remain an active field \cite{lib2022}, but one that is still niche and struggles to spread into the quantum information and communication community, which is already very mature. On our side, we have started to study the possibility of extending random projections to the quantum domain \cite{joly2025}. More generally, I am convinced that there is significant potential, in multimode quantum optics, in using complex media, both for their very high dimensionality and for their ability to easily couple the different degrees of freedom of light: spatial, temporal, polarization, orbital angular momentum, etc. In particular, an interest is emerging in communications through multimode fibers or turbulence, which is of great practical relevance. Another emerging field is quantum imaging \cite{defienne2024}, where these concepts make it possible to image through a scattering medium, or to perform adaptive optics \cite{cameron2024,verniere2026}.

\subsection{Optical computing}

Compared with the two previous paths, optical computing occupies a singular position: it is the only one of the three to have already led to a truly deployed device, the optical processor developed by LightOn from 2016 onwards, which performs random projections in dimensions of the order of a million. As for the use of light in complex media for computing and artificial intelligence, it seems clear that we are only at the beginning. Current implementations show that it is possible to work in very large dimensions, with a connectivity and an ease of fabrication unmatched by integrated photonic circuits or metasurfaces. Nevertheless, the random and fixed nature of the accessible transformations remains a strong limitation in terms of range of applications. More generally, optics, like most physical approaches to computing \cite{momeni2025}, suffers from the over-optimization of the AI field around deep learning and GPUs, which makes the emergence of new approaches very difficult, a phenomenon that Sara Hooker has called the ``hardware lottery'' \cite{hooker2021}: an idea succeeds or fails partly depending on whether or not it is compatible with the dominant hardware of the moment, and not only on its own merits. From this point of view, our recent approach of training a digital network with optical random projections shows an original path, in which an algorithm (DFA \cite{nokland2016}) and a piece of hardware, perfectly matched to each other, offer an alternative to GPUs and a possible way to escape the ``hardware lottery''.

Going beyond fixed random projections is also a possible path, for instance by nanofabricating an ad hoc medium, but this requires considerable effort in terms of fabrication (for instance by two-photon fabrication, such as Nanoscribe), as well as computationally, since it requires transposing inverse design concepts to 3D \cite{molesky2018}. Note that beyond optics, acoustics and electromagnetism \cite{momeni2023} also benefit greatly from these concepts and are being considered for artificial intelligence, or at least for analog information processing, thereby reducing the downstream computing needs.

\section{Conclusion: the synergy between the three paths}

As we have seen, a single property of the transmission matrix, its quasi-random character, can be viewed in three complementary ways: as a resource for computing, as a platform for quantum optics, and as a barrier for imaging (Figure~\ref{fig:synthese}). These three paths are also closely linked technologically: progress in modulators, in pixel count and speed, and progress in detector sensitivity (with the new single-photon cameras) benefit all of these approaches. The phase retrieval algorithms and the learning approaches based on random projections that are useful for imaging are often the very ones that can be accelerated optically \cite{gigan2022,dong2023,delloye_these}. Finally, the applications that we and the other groups working in the field have explored are inseparable from the very fundamental concepts of mesoscopic and statistical physics that underpin and nourish them. This is in particular the case for the use of the memory effect, which went in a few years from an extremely fundamental concept to an indispensable practical tool for imaging.

In our group, the boundary between these fields has always been porous, the bridges numerous, and this has been a strength rather than a source of dispersion. Imaging led us to computing, which in turn supports imaging. Quantum optics comes back to imaging, and positions itself as a platform for quantum machine learning. Finally, it should be stressed that the field of waves in complex media lies at the crossroads of a large number of disciplines and fascinating applications. It has allowed us to engage with different communities of physicists (specialists of statistical physics, biophysics, theoretical physics), but also with experts in neuroscience, chemists and mathematicians. It is a particularly rich field that forces us to reconsider our preconceptions about disorder, chaos and information. It is also the trajectory that this article recounts: a disorder first endured, then measured, then exploited, and tomorrow perhaps learned. This is, it seems to me, the spirit of the Les Houches School of Physics and of the Cécile DeWitt-Morette Prize: bringing communities together, and letting ideas emerge at the interfaces.

\section*{Acknowledgments}

My first thought goes to Hilton~B.~de Aguiar, with whom I co-lead the PICo team (Photonics, Information and Complexity) on a daily basis; the last ten years of this scientific adventure owe him a great deal. I must also highlight the major scientific influence of Mathias Fink and Claude Boccara, and of the institute they created, Institut Langevin, which was the cradle of the first part of this work. This work is above all the fruit of the talent and energy of all those who carried it out in the group, visitors, interns, PhD students and postdocs: Daria~Andreoli, Payvand~Arjmand, Nicolas~Bachelard, YoonSeok~Baek, Salim~Bennani, Jacopo~Bertolotti, Jonas~Binding, Baptiste~Blochet, Pierre~Bondareff, Antoine~Boniface, Thomas~Chaigne, Baptiste~Courme, Nathan~Curry, Michal~Dąbrowski, Hugo~Defienne, Louis~Delloye, Louisiane~Devaud, Xue~Dong, Jonathan~Dong, Morgan~Facchin, François~Figliolia, Rebecca~French, Jérôme~Gateau, Julien~Guilbert, Ivan~Gusachenko, Alexander~Haber, Pierre~Heidmann, Jianqi~Hu, Gianni~Jacucci, Kelly~Joaquina, Malo~Joly, Thomas~Juffmann, Ori~Katz, Vivek~Kumar, Lisa~Kurz, Thierry~Lapointe-Leclerc, Nathanael~Leclercq, Saroch~Leedumrongwatthanakun, Yandong~Li, Antoine~Liutkus, Maria José~Lo Faro, Amol~Mahurkar, Adrian~Makowski, David~Martina, Claudio~Moretti, Mickael~Mounaix, Ulysse~Najar, Awoke~Negash, Raj~Pandya, Davide~Pierangeli, Sébastien~Popoff, Amir~Porat, Baptiste~Portail, Mushegh~Rafayelyan, Boshra~Rajaei, Benjamin~Rauer, Romolo~Savo, Sam~Schott, Fernando~Soldevila, Benneth~Sturm, Kohei~Tsuchiyama, Lorenzo~Valzania, Caio~Vaz Rimoli, Andrew~Voitiv, Hao~Wang, Tengfei~Wu, Fei~Xia, Hankun~Yang, Shupeng~Zhao, Haitao~Zhou and Lei~Zhu. With many of them, the collaboration has continued, and still continues, well beyond their time in the group.

It owes just as much to our collaborators and their teams, whose contribution has been decisive. I cannot cite them all, but I would like to mention Walther~Akemann, Alexandre~Aubry, Amaury~Badon, Marco~Barbieri, Pascal~Berto, Sébastien~Bidault, Emmanuel~Bossy, Laurent~Bourdieu, Sophie~Brasselet, Daniel~Brunner, Hui~Cao, Rémi~Carminati, Igor~Carron, Adrien~Cavaillès, Edoardo~Charbon, B{\'e}atrice~Chatel, Claudio~Conti, Laurent~Daudet, Matthieu~Davy, Philipp~del Hougne, Kishan~Dholakia, Roberto~Di Leonardo, Angélique~Drémeau, Daniele~Faccio, Barbara~Fazio, Robert~Fickler, Christopher~Gies, Rachel~Grange, Samuel~Grésillon, Alexis~Grimaud, Simon~Gr{\"o}blacher, Marc~Guillon, Raphael~Jeanneret, Florent~Krzakala, Radek~Lapkiewicz, Julien~Launay, Jean-François~Léger, Geoffroy~Lerosey, Bruno~Loureiro, David~McCabe, Peter L.~McMahon, Otto L.~Muskens, Alfonso~Nardi, Tobias~Nöbauer, Lukas~Novotny, Ruben~Ohana, Dan~Oron, Gustave~Pariente, Mauro~Paternostro, Romain~Pierrat, Rafael~Piestun, Iacopo~Poli, Robert~Prevedel, Fabien~Quéré, François~Ramaz, Hervé~Rigneault, Stefan~Rotter, Alaa~Saade, Riccardo~Sapienza, Patrick~Sebbah, Anne~Sentenac, Brian~Smith, Jean-Marie~Tarascon, Gilles~Tessier, Alipasha~Vaziri, Cathie~Ventalon, Chloé~Vernière, Giorgio and Giovanni~Volpe, Ian~Walmsley, Gordon~Wetzstein and Logan~Wright.

I also wish to thank all my colleagues, researchers, engineers, technicians and administrative staff, at Institut Langevin and Laboratoire Kastler Brossel, as well as at ESPCI ParisTech, \'Ecole Normale Sup\'erieure, Sorbonne Universit\'e and CNRS.

This research was supported by the European Research Council (ERC), the French National Research Agency (ANR), the City of Paris, the research programs of the European Union (FET-OPEN, QuantERA, Marie Curie), the Swiss National Science Foundation (SNSF), the Human Frontier Science Program (HFSP), the National Institutes of Health (NIH), DARPA, the Chan Zuckerberg Initiative (CZI) and the Institut Universitaire de France, which I thank.

Finally, I thank the Acad\'emie des sciences, the Les Houches School of Physics and the CFM Foundation for Research for the C\'ecile DeWitt-Morette Prize, as well as the editors of \emph{Comptes Rendus. Physique} for their invitation.

\section*{Conflict of interest}

S.G. is a co-founder of LightOn.

\bibliographystyle{unsrtnat}
\bibliography{refs_CR_Physique_EN}

\end{document}